# Edge AI-Enabled Task-Oriented Semantic Communications for Next-Generation Wireless Mobile Networks

## Adaptive Knowledge Base and Model Updating

**Hong Chen[*], *Member, IEEE*, Iqra Batool, *Member, IEEE*, Fang Fang, *Senior Member, IEEE*, and Xianbin Wang, *Fellow, IEEE***

*H. Chen and I. Batool are with the Department of Electrical and Computer Engineering, University of New Brunswick, Fredericton, NB E3B 5A3, Canada (e-mail: hong.chen@unb.ca; dr.batool2@unb.ca). F. Fang is with the Department of Electrical and Computer Engineering and the Department of Computer Science, Western University, London, ON N6A 3K7, Canada (e-mail: fang.fang@uwo.ca). X. Wang is with the Department of Electrical and Computer Engineering, Western University, London, ON N6A 3K7, Canada (e-mail: xianbin.wang@uwo.ca).*

**Corresponding author: Hong Chen (e-mail: hong.chen@unb.ca).*

*Task-oriented semantic communication reduces network load by transmitting only task-relevant semantic information rather than all raw data, and its effectiveness depends on the matched knowledge bases (KBs) between the transmitter and receiver. However, KB matching cannot always be guaranteed in dynamic mobile networks due to changing user demands, mobile device mobility, and evolving environments. Knowledge mismatch may cause the receiver to misinterpret otherwise correctly transmitted semantics, impair semantic model performance and require model adaptation, degrade task accuracy, and potentially lead to incorrect decisions. Thus, maintaining KB alignment and adapting semantic models are significantly crucial; yet, KB and model updates compete with task traffic and execution for scarce radio, computing, and energy resources, while cloud-only updates introduce additional backhaul latency. To address these challenges, this article proposes a three-layer edge AI-enabled semantic network framework for adaptive KB and semantic model updating in next-generation wireless mobile networks. The framework incorporates three key designs: cooperative knowledge sharing to address KB mismatch issue, generative AI to generate mismatched KBs at the edge, and distributed learning to overcome the high computational demand of model updating. A novel six-stage control loop with operational specifics is further designed to integrate these key designs into a unified, continuously self-correcting lifecycle. We also present a wireless vehicular network case study to demonstrate the performance benefits of the proposed framework under practical task, radio, and computation constraints. We further identify emerging open research directions arising from the proposed framework, including real-world validation, joint orchestration, and standardization and trust.*

### Introduction

Task-oriented semantic communication has emerged as a promising artificial intelligence (AI)-driven approach for next-generation wireless mobile networks [1], [2], [3]. Instead of reproducing every source bit, it transmits only the semantic information needed for a specific task. This can reduce wireless traffic and ease the demand on limited spectrum and energy resources [4]. These gains, however, depend on the transmitter and receiver using compatible knowledge bases (KBs) and semantic models so that both sides interpret the transmitted information in the same level [5].

In a dynamic mobile network, this alignment cannot be taken for granted. Mobile device (MD) mobility, changing task demands, evolving application data, and limited device storage can cause the knowledge available at the transmitter and receiver to diverge [6], [7], [8]. A receiver may interpret correctly transmitted information using an incomplete or outdated KB, leading to inaccurate semantic recovery and degraded task performance. Moreover, since the shared KB also provides an important knowledge foundation for training and fine-tuning semantic models, KB mismatch can compromise model adaptation and cause the transmitter and receiver to evolve their semantic models based on inconsistent knowledge. This inconsistency can further amplify semantic misalignment and degrade communication performance over time. Such errors are particularly difficult to detect because the signal may be received correctly even though its task-relevant meaning is interpreted incorrectly.

Knowledge sharing provides a practical way to restore KB alignment. A receiver can obtain mismatched knowledge from the transmitter. For example, an MD sends the task-relevant semantic information to the associated edge server (ES) for task execution, it can share the mismatched knowledge with the ES beforehand. This reduces the need to fall back to conventional bit-oriented transmission and helps the transmitter and receiver maintain a consistent understanding of task-related information. However, KB updates compete with regular task traffic for the same network resources. The network must therefore decide what knowledge should be shared, when it should be transferred, and which source should provide it [9], [10].

A central cloud can offer a large global KB and substantial computing capacity, however, sending every update through the cloud introduces backhaul delay and communication overhead. Edge intelligence is an emerging technology to help by moving inference, KB maintenance, and lightweight model adaptation closer to MDs [6]. However, there are still several significant challenges remaining to address the KB mismatch and corresponding model updating problems. Distributed ESs may hold incomplete or different versions of the required knowledge and must determine how to collaborate with MDs, other ESs, and the cloud. Frequent KB exchange can create a heavy communication load, while semantic model updating places considerable computational demands on MDs and ESs with different capabilities. Mobility and intermittent connectivity make this coordination even more difficult. Existing research has addressed individual aspects of this problem. Prior studies have investigated semantic model design under dynamic data [7], knowledge-graph-driven semantic communication [8], and resource allocation for semantic transmission [11]. Federated learning has also enabled distributed semantic model training without centralizing raw data [12]. However, what remains lacking is an integrated adaptive framework that jointly manages KB and semantic model evolution, detecting KB drift, identifying and acquiring trusted knowledge, verifying updates, maintaining KB and model consistency across devices, and continuously monitoring task performance following adaptation.

To address this gap, we propose an edge AI-enabled framework for adaptive KB and semantic model updating. The main contributions are summarized as follows:

- We propose a three-layer edge AI-enabled semantic network framework with three key designs to address the urgent challenges: collaborative knowledge sharing to resolve KB mismatch, generative AI (GAI) to mitigate the communication overhead by generating mismatched knowledge at the edge, and distributed learning to address the computational demand of semantic model updating across network layers.
- We develop a novel six-stage control loop that integrates these designs into a unified, continuously self-correcting lifecycle for adaptive KB and semantic model updating. We further specify the operational mechanisms and decision criteria required to implement the control loop in practical wireless mobile networks.
- We present a wireless vehicular network case study to demonstrate the performance benefits of the proposed framework under practical task, radio, and computation constraints. We further identify emerging open research directions arising from the proposed framework.

## Overview of Task-Oriented Semantic Communication, Edge Intelligence and Semantic Networks, and Main Challenges

### *Task-Oriented Semantic Communication*

Task-oriented semantic communication focuses on transmitting task-related semantic information rather than all raw data bits, substantially reducing communication load and the essential KBs that must be exchanged [3]. Based on shared KBs between transmitter and receiver, task-related semantic information is extracted from source data prior to semantic and channel encoding; at the receiver, the signal undergoes channel and semantic decoding, followed by semantic restoration sufficient for the task rather than full reconstruction. In this process, the KB provides the task-specific concepts and contextual relationships needed to interpret semantic information, while the semantic model learns how to extract and recover task-relevant representations. Because the two are closely linked, updating the KB may also require the semantic model to be adjusted so that both continue to use the same semantic context.

Effective semantic communication depends on task-specific training, transmitter-receiver KB alignment, and semantic models that remain consistent with the current knowledge. The KB provides the concepts and contextual relationships needed to interpret semantic information, while the semantic model extracts and recovers task-relevant representations. Because these components are closely linked, certain degree of change in the KB may also require the model to be updated. In dynamic networks, however, these KBs can gradually drift out of alignment.

### *Edge Intelligence*

Edge intelligence places AI functions, including inference, lightweight training, and knowledge maintenance, at edge servers located close to end devices rather than exclusively in a distant cloud [6]. This reduces round-trip latency and backhaul traffic while providing greater computing and storage capacity than resource-constrained devices. Advances in model compression, split inference, and distributed training have made it increasingly practical to deploy these functions at the network edge [1].

By situating intelligence at the edge server tier rather than at the end device or the core cloud, edge intelligence occupies a middle ground: it stays close enough to end devices to preserve the latency benefits of local processing, while still pooling enough resources to support tasks a single device could not handle alone. This positioning lets the edge tier absorb responsibilities that were traditionally reserved for the cloud, such as continual model updates and coordination across multiple devices, without incurring the full round-trip delay of cloud offloading. As a result, edge intelligence has become a natural enabler for latency-sensitive, resource-intensive applications, including the task-oriented semantic communication systems considered in this work.

### *Semantic Networks for Next-Generation Wireless Mobile Systems*

Semantic communication suits next-generation wireless mobile networks well, where a large, growing mobile device population must be served under tight energy, storage, and spectrum budgets [4]. Transmitting only task-relevant semantics substantially reduces data load and conserves MD energy. At the same time, dynamic, intensive data collection leads to frequent

KB updating needs precisely when MDs have the least headroom to absorb that burden locally, motivating KB and model maintenance at the network edge, coordinated across a broader hierarchy when a single ES’s resources are not enough.

This coordination challenge intensifies with mobility: a vehicle or sensor well-served by one edge server’s KB may cross into another’s coverage area within seconds, carrying a local reference that no longer matches its new neighborhood’s semantic context. Meeting this challenge motivates a framework where knowledge maintenance is distributed across layers rather than concentrated in any one of them, each contributing at the timescale and resource budget it is best suited to.

### *Main Challenges*

Despite the potential of task-oriented semantic communication and edge intelligence, maintaining consistent and up-to-date knowledge and semantic models in dynamic mobile networks remains challenging. In particular, three interconnected challenges must be addressed.

**Knowledge Base Mismatch:** A transmitter cannot always know a receiver’s task-specific knowledge in advance [7], and existing designs mostly assume the two sides KBs already matched [8]. In practice, mobility, evolving tasks, and limited storage push KBs out of alignment. For example, if a receiver has not yet acquired a new object class or relocated resource, even a correctly transmitted message may be interpreted against an outdated KB, silently corrupting the downstream task. Moreover, a mismatch may affect only a small subset of task-relevant knowledge, making complete KB replacement inefficient. The network must therefore identify which entries are missing or outdated and locate an efficient update source. Because the semantic model is trained or fine-tuned based on the KB, KB changes that materially affect its semantic model performance may require corresponding model updates, creating an additional synchronization decision.

**Heavy Communication Overhead for KB Updating:** Repairing a knowledge mismatch could be sharing knowledge, however, which competes with task traffic for the same radio resources [9]. Knowledge updates could be larger than ordinary messages, so this cost is nontrivial even in good channel conditions. Under poor channel conditions, the resulting latency can exceed the task’s delay tolerance, and unreliable links can corrupt the update itself, leaving the KB still broken. The overhead further increases when many devices request overlapping knowledge updates at the same time. Repeatedly transmitting the same KB entries across neighboring devices and edge servers can waste both radio and backhaul capacity. The network must therefore determine what knowledge should be shared, when it should be transferred, and which communication path provides sufficient semantic benefit for its cost.

**High Computational Demand for Model Updating:** Updating a semantic model costs far more compute than running one, and a generalizable common KB is often cloud-located, too slow to reach for time-sensitive tasks. Pushing updates to the edge cuts latency but overloads edge devices with little spare compute. Federated approaches spread this load without centralizing raw data [12] but efficiently orchestrating that distribution remains an open problem. Variety in processing capacity, energy availability, and local data can produce widely varying model update times across participating devices. Mobility and intermittent connectivity may also interrupt training or cause model updates to become stale before aggregation. In addition, when KB changes require model adaptation, the updated model must align with the corresponding KB version; otherwise, it may no longer reflect the knowledge used for semantic interpretation.

## Edge AI-Enabled Task-Oriented Semantic Network Framework for Wireless Mobile Systems

To address the above challenges, we propose an edge AI-enabled task-oriented semantic network framework that integrates adaptive knowledge management and semantic model updating across three network layers: mobile devices, edge servers, and the central cloud. In this framework, edge AI serves as the key enabler for intelligent adaptation, providing the intelligence needed to dynamically manage knowledge and semantic models while leveraging the distributed resources across the network.

The framework incorporates three key designs to address the challenges identified above: collaborative knowledge sharing to resolve KB mismatch, generative AI for reducing the communication cost of KB updating by repairing mismatched KB at the edge, and distributed learning for addressing the computational demand of semantic model updating across network layers. These designs are coordinated through a novel six-stage control loop, which integrates them into a unified, continuously self-correcting lifecycle rather than treating them as three independent mechanisms.

Fig. 1 illustrates the proposed three-layer architecture. This section first explains how responsibilities are divided across the three layers so that each layer performs the tasks best suited to its resources and operating conditions. It then presents the three key designs that enable adaptive knowledge sharing and model updating. Finally, it describes the six-stage control loop that connects these key designs.

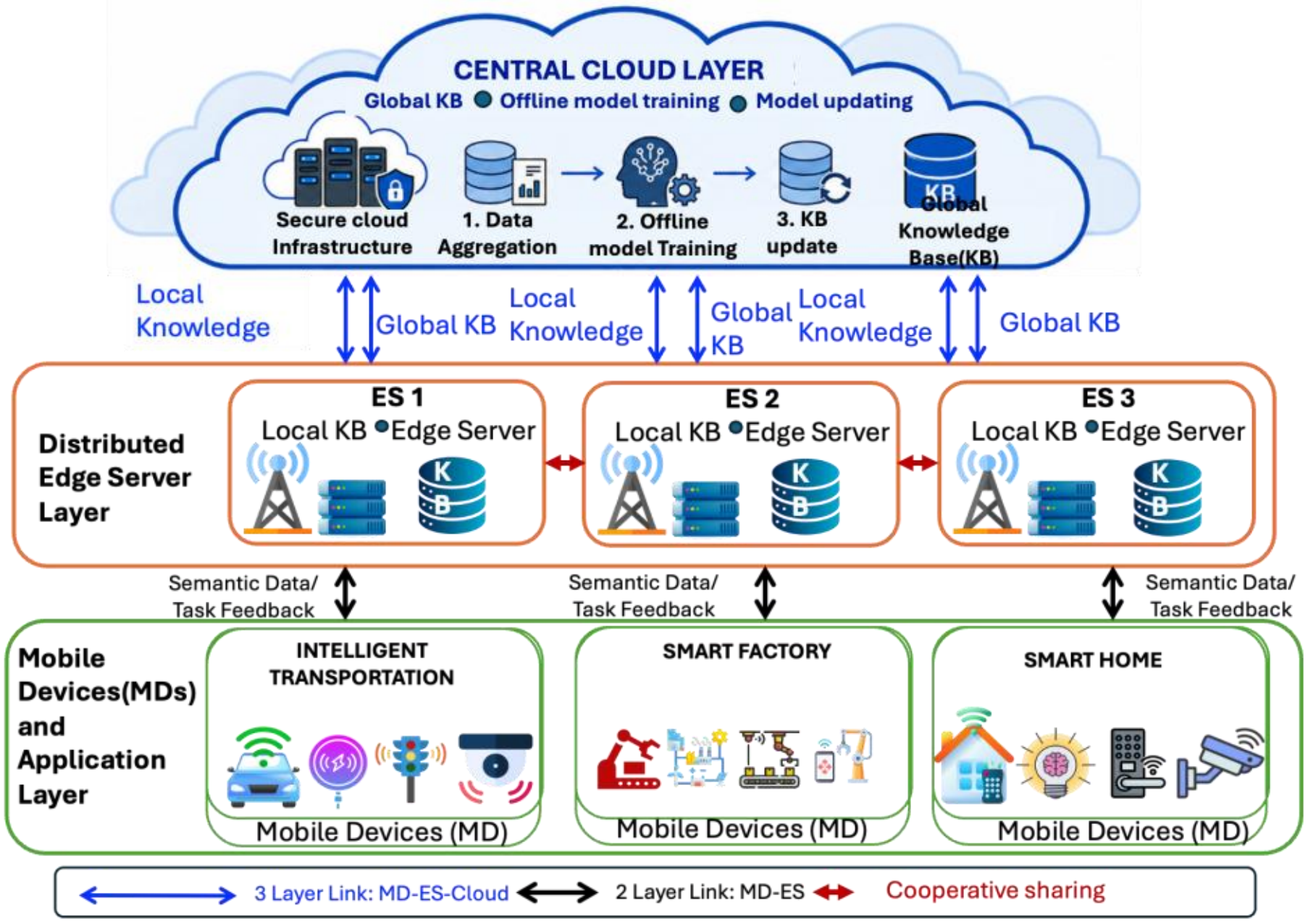

***Figure 1.*** *Edge intelligence-assisted task-oriented semantic communication network framework for next-generation mobile and wireless network systems.*

## *Three-Layer Architecture*

**Mobile Device Layer:** MDs span applications from intelligent transportation to smart factory and smart home sensing. Every device maintains a lightweight local KB and a compact semantic encoder. Because devices share limited compute, storage, and battery budget with other on-device functions, full-scale model training or large KB updates are not practical locally. Accordingly, MDs perform only lightweight, latency-critical semantic extraction and transmission, while resource-intensive sharing, generation, verification, and model training are handled by the ES or cloud layers.

**Distributed Edge Server Layer:** Distributed ESs, each co-located st an access point and now directly interconnected with one another, maintain a local KB covering devices they serve, execute semantic decoding and task execution, and are in charge of model updating, including online model training, in addition to local fine-tuning. When a device uploads knowledge to repair a KB mismatch, the ES absorbs and stores it directly; this device-ES path is known as the 2-layer collaboration. Positioning this responsibility at the edge, rather than centrally, is what keeps the update loop fast enough to matter: an ES is close enough to react within a service deadline yet resourced well enough to do more than a device ever could on its own.

**Central Cloud Layer:** The central cloud maintains a global, versioned KB and larger models that are too resource-intensive for routine edge execution. It aggregates validated updates, performs offline training, and distributes compressed model updates rather than full model parameters back to ESs. It is reachable as a fallback through the 3-layer path but is not placed in any latency-critical real-time path, since backhaul delay can violate service deadlines. The cloud’s role is therefore intentionally different from those of the device and ES layers: while the lower layers prioritize responsiveness, the cloud prioritizes broader knowledge coverage and computational capacity, capturing patterns and inconsistencies that may not be visible to any individual ES.

## *Key Designs*

Fig. 2 summarizes the three proposed designs: cooperative knowledge sharing, GAI/LLM-assisted KB updating, and distributed learning-enabled model updating. Cooperation supplies missing knowledge from MD, a neighboring ES or the cloud, generation supplies it when cooperation cannot, and distributed learning keeps the model in step with the updated KB.

**Collaborative Knowledge Sharing:** A device can directly share its mismatched knowledge with its associated ES, while the ES can further retrieve the required knowledge from the central cloud’s global KB through the backhaul when it is unavailable within the ES. This three-layer collaboration enables knowledge to be progressively sourced from distributed ESs, and the cloud based on KB availability and network conditions. In particular, the ES layer collaboration is essential because neighboring ESs can provide complementary knowledge with lower latency and communication cost than cloud-based retrieval, while jointly leveraging their distributed KBs and computing resources. To enable fully distributed collaboration among ESs, multi-agent deep reinforcement learning can be employed, with an agent deployed at each ES to make local knowledge sharing decisions while coordinating with neighboring agents. This edge AI-enabled approach allows ESs to jointly adapt knowledge sharing strategies to dynamic task demands, KB states, channel conditions, and resource availability without relying on centralized decision making.

**GAI/LLM-Assisted KB Updating:** When the required knowledge cannot be retrieved from nearby ESs within the task deadline, relying on the central cloud may incur substantial backhaul delay and communication overhead, while falling back to raw-bit transmission sacrifices the efficiency of semantic communication. Generative AI provides an alternative by generating or reconstructing missing KB entries closer to where they are needed, thereby reducing the need for distant knowledge transfer [13], [14]. Generation, however, is used as a fallback rather than a replacement for trusted knowledge retrieval, since retrieved knowledge has established provenance whereas generated content may be inaccurate or inconsistent. Lightweight generative models can be deployed at ESs for latency-sensitive KB repair, while larger cloud-based models can support more complex cases when time and resource conditions permit. The selection of the generation model should balance model capability, inference latency, computational cost, and KB-repair accuracy, and all generated knowledge must be verified before being incorporated into the KB.

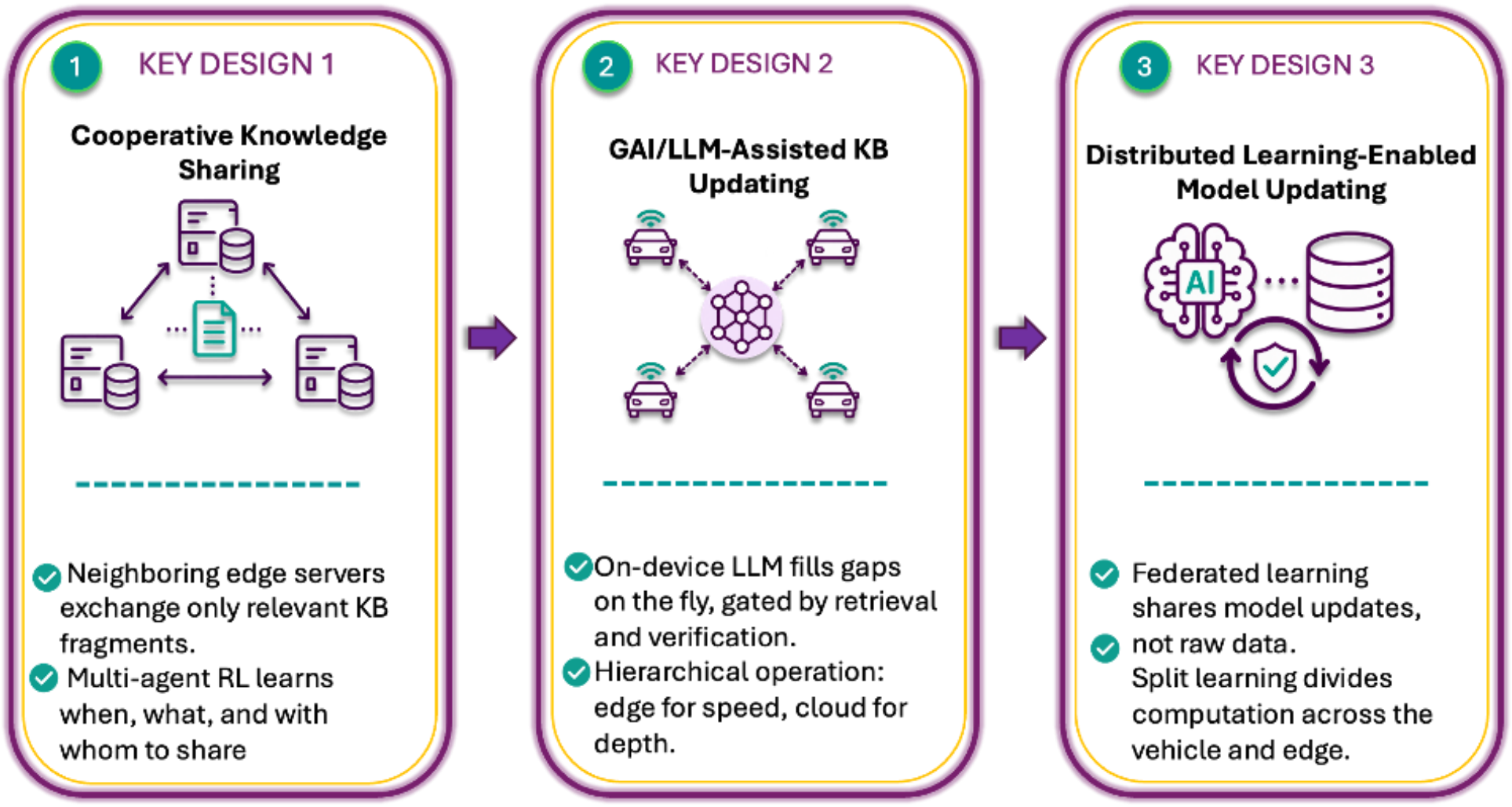

***Figure 2.*** *The three key designs realizing the adaptive control loop: cooperative knowledge sharing, GAI/LLM-assisted KB updating, and distributed learning-enabled model updating.*

**Distributed Learning-Enabled Model Updating:** Since semantic models are trained or fine-tuned based on the underlying KB, sufficiently significant KB changes may require corresponding model adaptation to preserve semantic consistency. To address the substantial computational demand associated with such adaptation, the proposed framework employs distributed learning as its third key design, leveraging federated learning (FL) and split learning (SL) [12] across the device, ES, and cloud layers. The ES layer plays a central coordinating role, orchestrating the update process and performing online training/fine-tuning when local data and resource conditions warrant it. In FL, devices and ESs train locally and exchange model updates rather than raw data, allowing the shared semantic model to benefit from distributed knowledge and data while reducing direct data exposure. SL further partitions the model at a designated cut layer, enabling resource-constrained devices to execute lightweight front-end components while computationally intensive training is handled by the ES or cloud. Together, FL and SL enable KB-aware semantic model adaptation to be aligned with the available computational resources across layers to maintaining consistency between evolving KBs and semantic models for privacy-aware and resource-efficient model updating.

### *Six-Stage Control Loop*

The six-stage control loop shown in Fig. 3 coordinates the three key designs across the device, ES, and cloud layers. When KB drift is detected, the framework first attempts to retrieve trusted knowledge and invokes generation only when timely retrieval is unavailable. Retrieved and generated candidates are verified before the KB is updated, while corresponding semantic model adaptation is triggered only when the KB change may affect the performance. Task performance is then monitored to detect unsuccessful updates and the process restarted, creating a self-correcting lifecycle. The control loop connects all three layers, allowing detected KB changes to trigger appropriate retrieval, generation, or escalation across the hierarchy as needed. We also provide the operational specifics of the control loop to clarify how the proposed framework can be practically implemented.

**1. Detect Drift:** a device or ES detects drift using task-error rate, KB entry age, or embedding-space divergence from a neighbor’s KB.

**2. Retrieve:** it retrieves a matching knowledge fragment from a trusted neighboring ES or the cloud.

**3. Generate (fallback only):** a generative model generates a candidate entry only when trusted retrieval cannot supply one in time.

**4. Verify:** every candidate, generated or retrieved, is verified against onboard checks and an independent neighbor report before it is trusted.

**5. Synchronize:** the accepted update is synchronized with the paired model weights under one version tag.

**6. Monitor:** downstream task quality is monitored afterward so an unsafe or stale update can be rolled back, which re-triggers detection.

### *Operational Specifics of the Control*

Making the loop operational also requires committing to specifics that a magazine-length treatment can only sketch, but should not leave entirely undefined:

- **Drift metrics and thresholds:** each of the three drift signals named in Stage 1 is paired with a concrete trigger condition rather than left as an unspecified “divergence”: a calibrated task-error bound, a declared KB-entry expiry, or a fixed embedding-space distance.
- **Trusted-neighbor selection:** immediately neighboring ESs, ranked by recent update-acceptance history rather than proximity alone.
- **Consistency-test inputs:** the candidate object is checked against onboard sensor readings, static map constraints, and an independent neighbor report.
- **Update acceptance threshold:** a candidate is accepted only if its confidence exceeds a minimum threshold and it agrees with at least two of the three checks; otherwise, the system abstains and falls back to conventional bit-oriented communication, trading higher bandwidth cost for avoiding an unverified update.
- **Conditional KB/model version handling:** Model adaptation is triggered only when a KB change exceeds a pre-defined threshold and may affect model performance. In such cases, the updated KB and model are maintained under a consistent version tag.
- **Handoff during an in-flight update:** an update already accepted at the previous ES completes and is tagged before handoff; an update still in the retrieval or verification stage is re-requested at the new ES using the same version tag, so it is resumed rather than duplicated.

The designed control loop unifies the three designs into a self-correcting lifecycle.

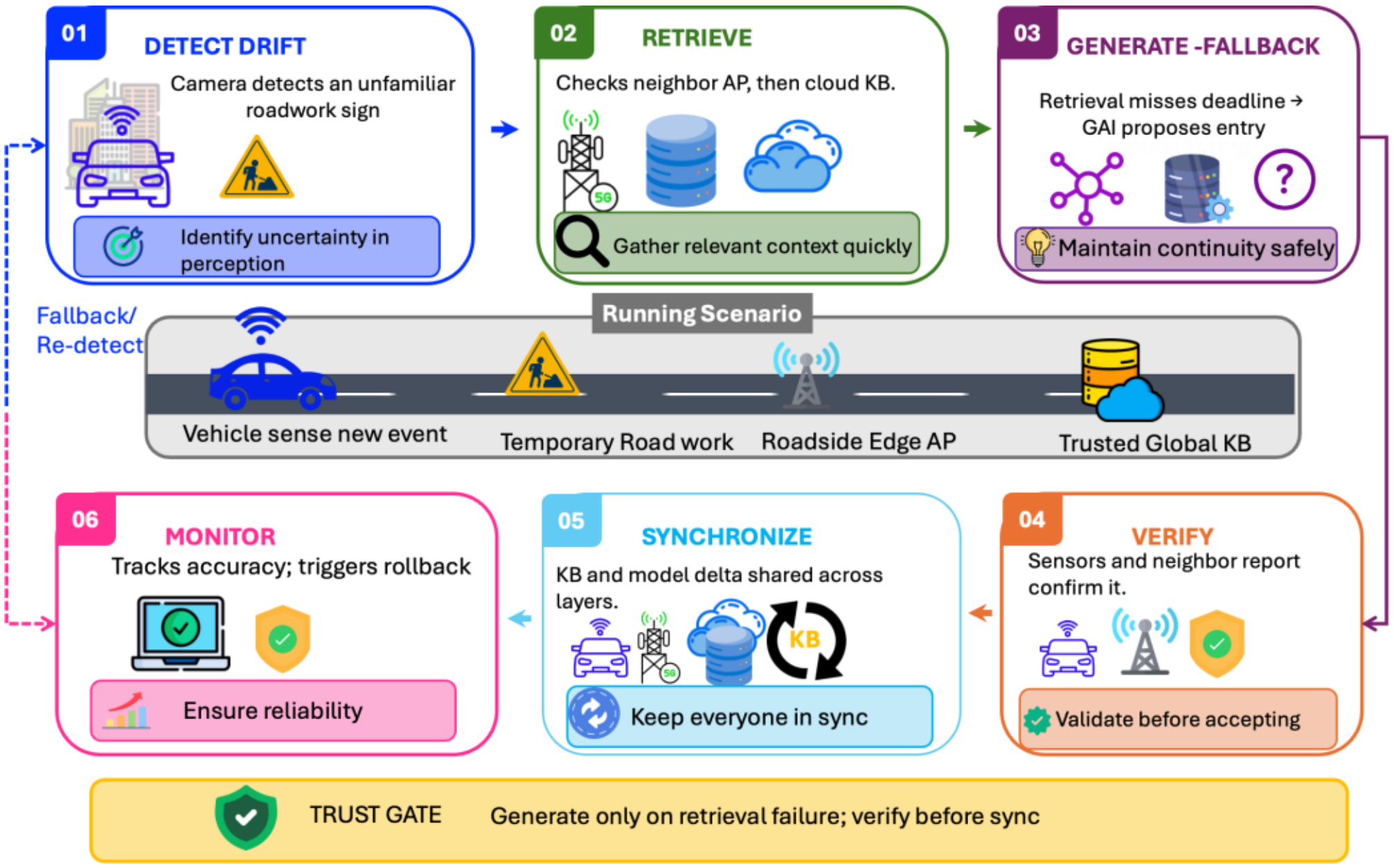

***Figure 3.*** *Six-stage adaptive control loop running on a vehicular example: detect drift, retrieve, generate (fallback only), verify, synchronize, and monitor, with a trust gate ensuring generation is used only after retrieval fails and every candidate is verified before synchronization.*

## Case Study: Collaborative Knowledge Sharing in Wireless Vehicular Networks

This section illustrates a collaborative knowledge sharing case study in wireless vehicular networks, which is the natural first candidate for validation, since it builds directly on an established semantic rate-maximization formulation [9] that this article can instantiate concretely. The case study follows the two-stage structure of [9]: each device-ES pairing is first solved to jointly optimize the knowledge-sharing decision, communication mode, and extraction ratio, deciding what to share, how, and how much to communicate, and Kuhn-Munkres matching then resolves device-ES association on top of these optimized outcomes, deciding who shares with whom.

Separating the two stages this way keeps the association problem tractable: solving for optimal content and association simultaneously would require exploring a combinatorial space, while solving content first and matching second reduces to a well-understood assignment problem. The study evaluates a single sharing decision within this loop, not the full time-evolving drift-detect-resynchronize cycle; this scope is deliberate rather than a shortcut, since isolating one decision is what makes the resulting comparison across collaboration depths attributable to sharing itself, rather than confounded with how drift accumulates or resolves over time.

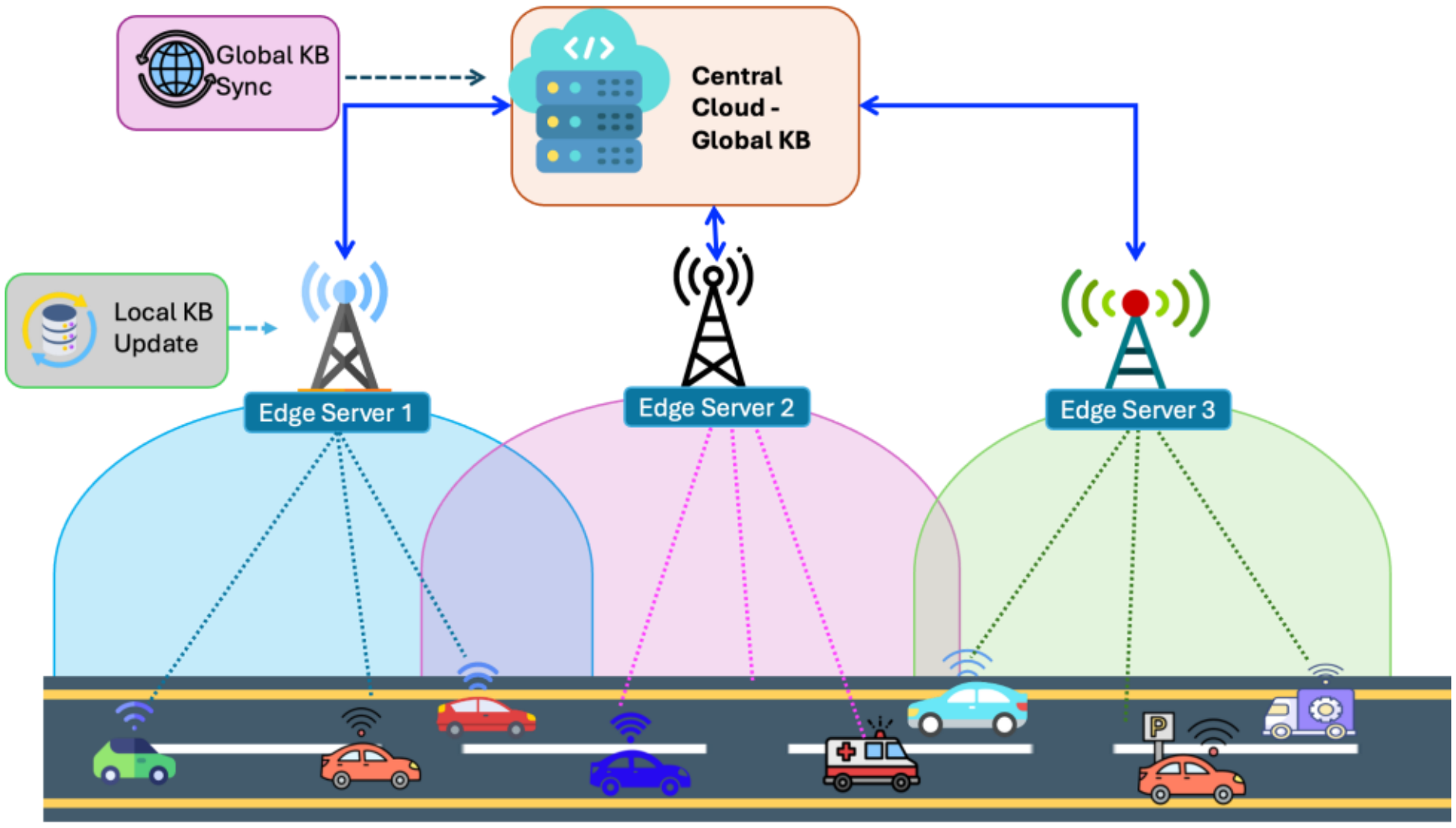

***Figure 4.*** *Case study: three roadside ESs (RSUs; 200 m overlapping coverage) plus a central cloud. Vehicles in overlap zones have multiple candidate ESs, resolved via Kuhn-Munkres matching.*

## *Scenario and Setup*

One central cloud, three roadside ESs with overlapping 200 m coverage along a road segment, matching scenario parameters reported for highway roadside unit deployments in [15], and 15 vehicles, so association is a genuine decision rather than fixed. 10 knowledge classes are defined; each vehicle needs 5-7, and each ES stores 6. Three collaboration depths are compared: 1-layer, no sharing, mismatches fall back to bit transmission; 2-layer, a vehicle may upload a mismatched class to its ES; 3-layer, the ES may instead fetch it from the cloud when cheaper, for example under a poor vehicle channel. Knowledge classes are selectively shared based on their contribution to the vehicles’ overall effective semantic rate, considering the prevailing channel conditions and task requirements.

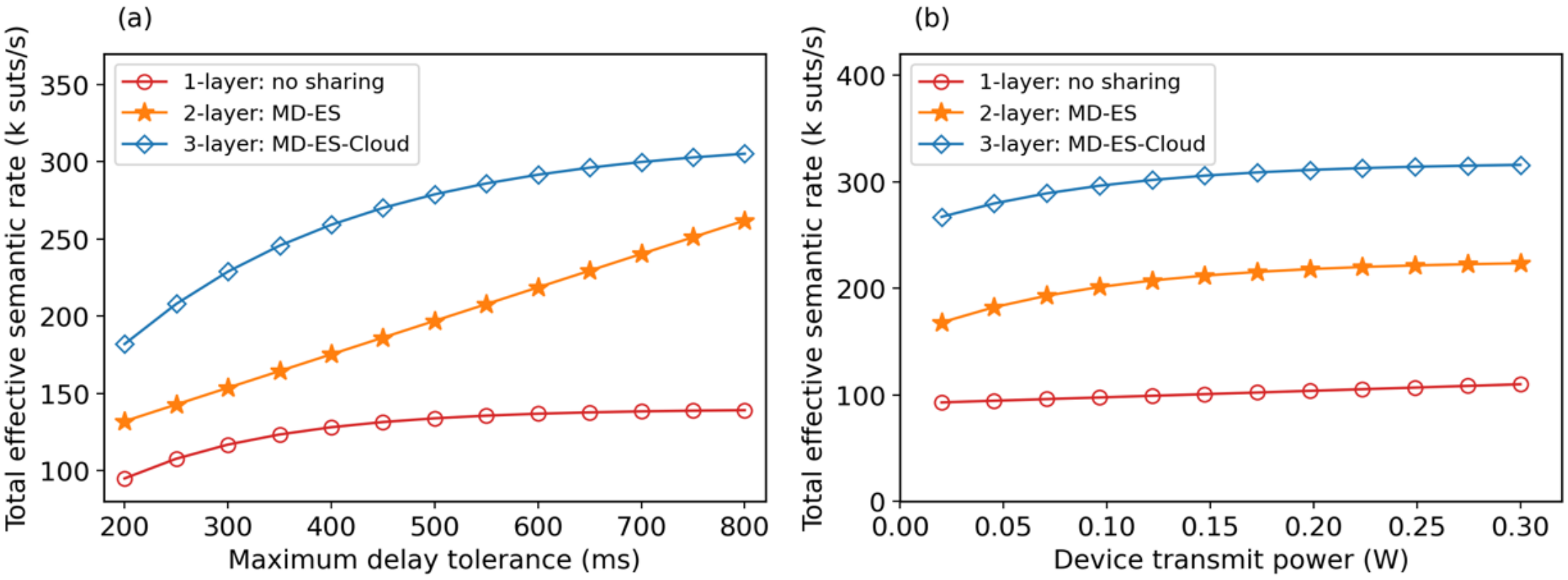

***Figure 5.*** *Total effective semantic rate under the three collaboration depths. (a) versus maximum delay tolerance, at 0.1 W transmit power. (b) versus device transmit power, at 500 ms delay tolerance.*

## *Results*

Fig. 5(a) shows the effective semantic rate increases with delay tolerance for all schemes. The one-layer scheme gradually saturates because it cannot exploit additional time for knowledge sharing, whereas the two-layer scheme benefits from device-ES cooperation and the three-layer scheme gain further from cloud access. Fig. 5(b) shows that all schemes improve with transmit power before approaching saturation. The three-layer scheme retains the highest rate, particularly at low power, because cloud fallback reduces dependence on the device-ES channel. The ordering 3-layer ≥ 2-layer ≥ 1-layer holds throughout and was verified over 100 trials, with all constraints satisfied. Sharing uses a low-complexity greedy heuristic, while the extraction search selects the minimum ratio meeting the accuracy threshold. Future work will evaluate the optimality gap and validate the results using measured traces.

## Open Research Directions and Outlooks

Several open questions remain, both at the level of the key designs and closer to the case study. We highlight three directions for future work:

- **Calibration against real vehicular traces:** Quantifying the combined gap between the K-M association and marginal-gain sharing heuristics and the fully joint-optimum solution, and validating both against measured traces and a testbed, would strengthen the case for deployment. This would also clarify how sensitive the reported gains are to the illustrative parameters, since real traffic and channel traces could shift the specific numbers even if the qualitative ordering across collaboration depths holds. A public benchmark built from such traces would let future KB-sharing mechanisms be compared on common ground rather than each requiring its own bespoke simulation setup.
- **Joint device-ES-ES orchestration:** The case study proceeds in two stages: each device-ES pair first optimizes its knowledge-sharing decision, communication mode, and extraction ratio, then K-M matching assigns devices to ESs based on those fixed outcomes. ES-to-ES sharing, confirmed by Fig. 1, sits outside this pipeline. A more advanced approach would fold it in as a third decision variable solved jointly with the other two, letting the optimizer choose, per mismatched class, whether device upload or ES-to-ES pulling is cheaper. This would extend the rate-maximization structure of [9] from a two-tier device-ES problem to a three-tier device-ES-ES one, rather than leaving ES-to-ES sharing unconnected.
- **Standardization and trust:** KB versioning and interoperability across heterogeneous ESs and vendors, along with privacy and trust guarantees for shared knowledge fragments, remain broader challenges for the field. Without a shared version-tagging and provenance format, an ES from one manufacturer may have no reliable way to validate a KB delta or model update from another, undercutting the cooperative sharing this article proposes at exactly the scale where it matters most. Early coordination with standardization bodies, rather than a retrofit after deployment, would keep this interoperability problem tractable as heterogeneous hardware proliferates.

## Conclusion

This article proposed an edge AI-enabled semantic network framework for adaptive KB and semantic model updating in next-generation wireless mobile networks, organized into MD, ES, and central cloud layers. We proposed three key designs in collaborative knowledge sharing, GAI-assisted KB updating, and distributed learning-enabled model updating to address the existing main challenges. A novel six-stage control loop was proposed to integrate these designs into a continuous, self-correcting process for maintaining KB and model updating, rather than treating updating as a one-time operation. We presented a validated simulation case study of cooperative knowledge sharing, confirming that deeper collaboration, from no sharing to device-ES to device-ES-cloud, delivers a total effective semantic rate typically substantially higher than shallower collaboration, saturating with delay tolerance and mattering most when the device’s own channel is poor. The open research directions outline the remaining calibration, joint orchestration, and standardization and trust work.